\documentclass[conference]{IEEEtran}
\IEEEoverridecommandlockouts

\usepackage{cite}
\usepackage{amsmath,amssymb,amsfonts}
\usepackage{algorithmic}
\usepackage{graphicx}
\usepackage{textcomp}
\usepackage{xcolor}
\usepackage{balance}
\usepackage{booktabs}   
\usepackage{microtype}
\usepackage{url}
\usepackage{subcaption}
\usepackage{multirow}
\usepackage{makecell}
\usepackage[inline]{enumitem}
\usepackage{tikz}
\usepackage{xparse}
\usetikzlibrary{shapes.geometric, arrows, positioning}
\usepackage[most]{tcolorbox}

\def\BibTeX{{\rm B\kern-.05em{\sc i\kern-.025em b}\kern-.08em
    T\kern-.1667em\lower.7ex\hbox{E}\kern-.125emX}}

\tcbset{textmarker/.style={enhanced, parbox=true, breakable, boxrule=0mm, boxsep=0.5mm, arc=0mm,
outer arc=0mm, left=1mm, right=0mm, top=0mm, bottom=0mm, toptitle=1mm,
bottomtitle=1mm, oversize, frame hidden, before skip=4pt, after skip=4pt}}
\newtcolorbox{promptBox}{textmarker, borderline west={1pt}{0pt}{black}, colback=black!5!white}
\newtcolorbox{takeawaysBox}{textmarker, borderline west={1pt}{0pt}{blue}, colback=black!0!white}
\newtcolorbox{limitationBox}{textmarker, borderline west={1pt}{0pt}{red}, colback=black!0!white}

\ExplSyntaxOn
\NewDocumentCommand{\takeaways}{m}
{
  \begin{takeawaysBox}
  \textbf{Takeaways.}~
  \tl_if_in:nnTF {#1} {\item}
    {
      \begin{enumerate*}[label=\textbf{(\roman*)}]
      #1
      \end{enumerate*}
    }
    {
      #1
    }
  \end{takeawaysBox}
}
\ExplSyntaxOff
\newcommand{\limitations}[1]{\begin{limitationBox}\textbf{Limitations.} #1\end{limitationBox}}

\usepackage{hyperref}

\begin{document}

\title{Revisiting the Performance of Privacy-Preserving DNS Resolution: An Evaluation of ODoQ}

\author{\IEEEauthorblockN{Prakriti Tripathi, Aditya Kulkarni, and Tamal Das}
\IEEEauthorblockA{\emph{Indian Institute of Technology Dharwad, India} \\
\{prakriti.tripathi, aditya.kulkarni, tamal\}@iitdh.ac.in}
}

\maketitle

\begin{abstract}
Oblivious DNS protocols hide the client's IP address from the recursive resolver by relaying encrypted queries through a proxy. Oblivious DNS-over-QUIC (ODoQ) was proposed as a faster alternative to Oblivious DNS-over-HTTPS (ODoH). We implement ODoQ, and compare it with ODoH over both HTTP/3 and HTTP/2, on one controlled testbed, and measure 144,000 queries under emulated delay and packet loss, with reused connections, full handshakes, and 0-RTT session resumption. Our results show that the oblivious approach adds less than 1.5~ms of computation over DoQ. The median resolution time of ODoQ stays within 1~ms of ODoH over HTTP/3 for every connection type, so the advantage of ODoQ over ODoH over HTTP/2 comes from QUIC: at 50 and 100~ms RTT, ODoH over HTTP/2 needs one more round trip for every new connection and shows up to 2.3$\times$ higher 95th-percentile latency under 5\% packet loss. We also find that the ODoQ proxy must keep a persistent connection to the resolver, and that the RSA-OAEP key transport makes ODoQ queries about twice as large on the wire as ODoH queries (406 versus 216 bytes).
\end{abstract}


\section{Introduction}
\label{sec:Introduction}
The Domain Name System (DNS) maps domain names to corresponding IP addresses. It consists of three fundamental entities: client, recursive resolver and nameservers (root, top-level domain (TLD), and authoritative). In the DNS resolution process, a client requests the recursive resolver to resolve a domain, say \texttt{x.com} to its corresponding IP address. The resolver then queries the root nameserver, which responds with the \texttt{.com} \texttt{NS} address. Subsequently, the resolver queries the \texttt{.com} TLD nameserver for \texttt{x.com}, for which the TLD nameserver responds with the \texttt{x.com} \texttt{NS} address. Finally, the resolver queries the \texttt{x.com} authoritative nameserver and requests the \texttt{A} record for \texttt{x.com}, receiving the corresponding IP address in response. The recursive resolver caches it and forwards to the client.

The infrastructure of the DNS protocol has long been a prime target for attackers, both as a direct victim and as an amplification vector in large-scale DDoS campaigns~\cite{cloudflare_ddos}. Beyond these attacks, the design choice of resolving domain names to IP addresses in plaintext has made traditional DNS over port 53 (Do53) vulnerable to privacy threats. Plaintext DNS traffic enables possible eavesdropping on the network path between clients and recursive resolvers, allowing on-path entities to observe queries and profile clients. To mitigate the eavesdropping problem, encryption-based DNS protocols such as DNS-over-TLS (DoT)~\cite{DoT_RFC}, DNS-over-HTTPS (DoH)~\cite{DoH_RFC}, and DNS-over-QUIC (DoQ)~\cite{DoQ_RFC} have been proposed, standardized by the IETF, and deployed by many organizations. These protocols encrypt DNS queries and responses between the client and the resolver, preventing eavesdroppers from accessing DNS contents. However, while these protocols remove the possibility of profiling by eavesdroppers, the recursive resolver still has access to both the client's IP address and the queried domain name, still enabling it to profile the clients.

A recent study~\cite{schmid2021thirty} discusses that DNS network operators can examine a large-scale volume of DNS queries to facilitate extensive monitoring. Additionally, even when DNS traffic is encrypted using protocols like DoT and DoH, client profiling can still occur due to traffic analysis. Empirical measurements~\cite{Empirical_DPRIVE} show that passive adversaries can exploit characteristics such as the size of encrypted DNS transactions to reduce the range of potential queried domains, even without accessing plaintext data. Inspired by these findings, RFC~8467~\cite{RFC_8467} specifies policies for padding DNS queries and responses to fixed block sizes to minimize information leakage via packet sizes. Nonetheless, padding-only defenses fail to remove resolver-side visibility since it can still observe both the client's IP address and the queried domain name.

To preserve the client's privacy even from recursive resolvers, \textit{oblivious} DNS protocols have been proposed, such as Oblivious DNS (ODNS)~\cite{schmitt2019oblivious} and Oblivious DNS-over-HTTPS (ODoH)~\cite{ODoH_RFC}, which introduce an intermediary relay to decouple the client's identity from the queried domain name. A recent protocol, Oblivious DNS-over-QUIC (ODoQ)~\cite{ODoQ_Protocol}, has been proposed, combining the privacy guarantees of oblivious DNS with the performance benefits of QUIC. In this paper, we implement and empirically evaluate this protocol. A fair comparison requires all protocols to run under identical network conditions and on comparable software, so we evaluate ODoQ, ODoH, and DoQ on the same controlled testbed. Since the connection setup cost depends on the state of the client's connection, we distinguish three connection states. A \textit{warm} connection is already established and reused for subsequent queries. A \textit{cold} connection is newly established for a query and therefore includes the full handshake. A \textit{resumed} connection is newly established using a TLS session ticket from an earlier connection, which allows the client to send the query as 0-RTT data together with the handshake. The following are our key contributions.
\begin{enumerate}[nosep]
    \item We implement \textit{Oblivious DNS-over-QUIC (ODoQ)} and ODoH over both HTTP/3 and HTTP/2 on the same software stack and testbed, release the code, and the testbed configuration~\cite{Script_Code_Base}.
    \item We experimentally evaluate the DNS resolution latency and message sizes of DoQ, ODoQ, and ODoH under emulated network delay and packet loss, with warm, cold, and resumed (0-RTT) connections, across 144,000 queries.
    \item We quantify the cost of the proxy's connection management and show that the proxy must keep a persistent connection to the resolver.
\end{enumerate}

The rest of this paper is organized as follows. Section~\ref{sec:Related_Work} describes various protocols that offer security and privacy to the plaintext DNS. Section~\ref{sec:Proposed_Work} discusses the ODoQ protocol. Section~\ref{sec:Experimental_Evaluation} describes our implementation and testbed, and evaluates the resolution latency and message sizes of the protocols. Section~\ref{sec:conclusion} concludes the work with a few future directions.

\section{Related Work}
\label{sec:Related_Work}
Several protocols, such as DoT~\cite{DoT_RFC} and DoH~\cite{DoH_RFC}, have been standardized to encrypt DNS queries and responses between client and resolver. These protocols secure the DNS traffic over TLS and HTTPS, respectively, and mitigate the eavesdropping problem.

With the standardization of the QUIC transport protocol~\cite{gQUIC_RFC}, the DNS ecosystem further evolved through DoQ~\cite{DoQ_RFC}. QUIC runs over UDP and provides transport security, congestion control, and multiplexing, eliminating TCP's head-of-line blocking problem. As a result, DoQ reduces connection establishment time by requiring fewer RTTs than TCP-based DNS transports and can further reduce latency through 0-RTT connection resumption.

Despite these advances, DoT, DoH, and DoQ do not fully preserve the client's privacy, as the recursive resolver can still profile the client using its IP address and the queried domain name. To preserve the client's privacy by maintaining the encrypted communication of DNS resolution, \textit{oblivious} DNS protocols (ODNS~\cite{schmitt2019oblivious} and ODoH~\cite{ODoH_RFC}) have been proposed, in which an intermediary proxy is introduced between the client and the resolver. In this design, the client encrypts its DNS query using the resolver's public key, ensuring that the proxy observes only the client's IP address and not the domain name, while the resolver observes only the domain name and not the client's IP address. Thus, the oblivious DNS protocols decouple the client's identity. ODoH, published as an experimental RFC, standardizes this approach using HTTP as the transport between the client, proxy, and resolver.

However, ODNS carries the encrypted query over traditional DNS, and ODoH deployments typically run HTTP/2 over TCP and TLS between the client and proxy, as well as between the proxy and resolver. This increases connection setup time, often requiring multiple RTTs before DNS resolution can begin. To reduce this overhead, ODoQ has been proposed~\cite{ODoQ_Protocol}, which leverages QUIC connections between the client-proxy and proxy-resolver, thereby reducing connection establishment time to a single handshake and enabling 0-RTT resumption on subsequent connections. Note that ODoH can also run over HTTP/3, which gives it the same QUIC transport. We therefore evaluate ODoH over both HTTP versions to separate the effect of the transport from that of the HTTP layer.

\section{Protocol Design of ODoQ}
\label{sec:Proposed_Work}
\begin{figure}[!b]
    \centering
    \includegraphics[scale=0.44]{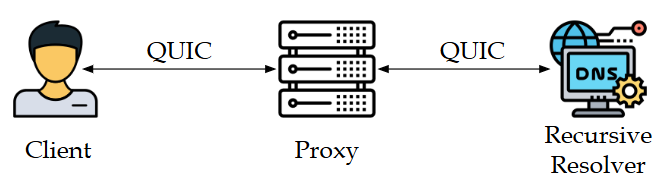}
    \caption{ODoQ deployment consisting of a client, an intermediary proxy, and a recursive resolver.}
    \label{fig:setup}
\end{figure}

In this section, we describe our implementation of ODoQ~\cite{ODoQ_Protocol}. The system consists of three logical entities in the client-resolver subsystem: a client, an intermediary proxy, and a recursive resolver, as illustrated in Figure~\ref{fig:setup}.
\begin{table}[t]
    \centering
    \caption{Notation used in the ODoQ Protocol}
    \label{tab:odoq-notation}
    \scriptsize
    \begin{tabular}{@{}ll@{}}
    \toprule
    \textbf{Notation} & \textbf{Description} \\
    \midrule
    $SYM_{Key}$ & Client-generated response key \\
    $nonce$ & New value generated per query \\
    $DNS\_Query$ & Plaintext DNS request \\
    $DNS\_resp$ & DNS response \\
    $AESKey$ & Ephemeral AES key \\
    $Pub_K^{RR}$ & Resolver's public key \\
    $Q$ & Plaintext query $(SYM_{Key} \,\|\, nonce \,\|\, DNS\_Query)$ \\
    $Q'$ & Encrypted DNS request using AES-GCM \\
    $AES'_{Key}$ & Encrypted $AESKey$ \\
    $M$ & Encrypted DNS response \\
    $WirePacket$ & QUIC payload from client to proxy \\
    \bottomrule
    \end{tabular}
\end{table}
The \textit{client} initiates DNS resolution by issuing queries over QUIC. The \textit{proxy} acts as an oblivious intermediary that forwards encrypted queries while decoupling the client's network identity from the requested domain. The \textit{resolver} performs standard DNS resolution and returns encrypted responses to the client via the proxy.

All communication between entities is carried over QUIC connections authenticated using X.509 certificates issued by a private certificate authority, and both the client and the proxy verify the certificate of their peer. ODoQ's cryptographic design follows a hybrid encryption approach: DNS queries and responses are protected using symmetric authenticated encryption, while ephemeral symmetric keys are protected using the resolver's public key. This design ensures that the proxy cannot observe DNS contents, while the resolver remains unaware of the client's IP address.

\textit{Privacy Assumption:} We assume that the proxy and resolver do not collude. The proxy knows the client's IP but not the query, and the resolver knows the query and not the client's IP rather looks the proxy's IP address. An adversary or party that controls both, or who can both link and correlate the timing of messages, can link clients to their queries; such attacks are out of the scope of this work.

\begin{figure}[t]
    \centering
    \includegraphics[width=\columnwidth, trim=0 0 0 3, clip]{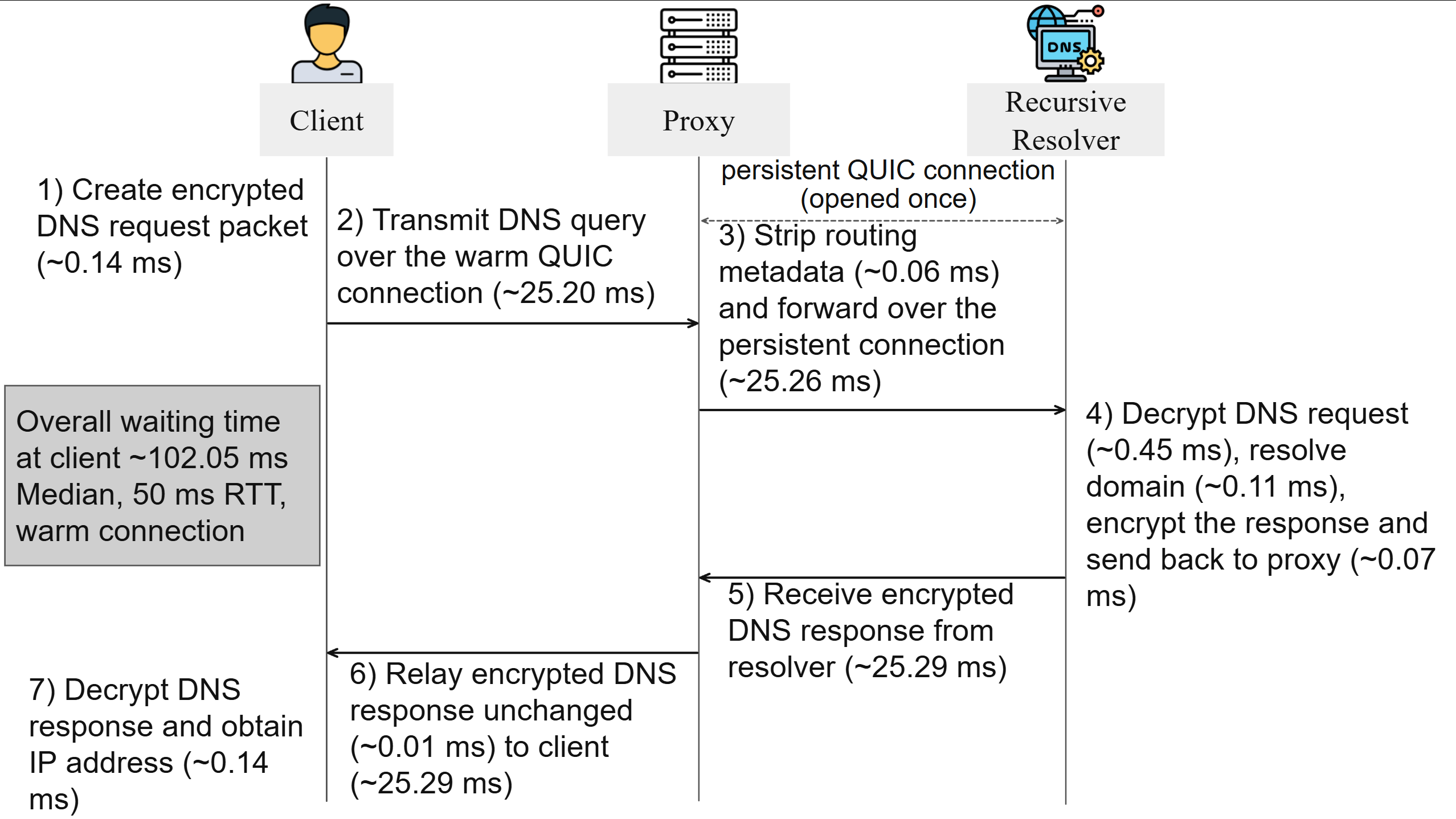}
    \caption{ODoQ call flow over a warm client connection at 50~ms RTT with a cache hit. Values are median per-step times over 450 queries; network steps include QUIC processing at both ends.}
    \label{fig:timing}
\end{figure}

Table~\ref{tab:odoq-notation} summarizes the notation used throughout the ODoQ protocol description, including cryptographic keys, message components, and packet-level fields referenced in the subsequent workflow. Figure~\ref{fig:timing} summarizes the protocol execution, and the detailed request-response workflow is described as follows.
\begin{enumerate}[nosep]
    \item \textit{Client-side query construction}: The client generates a per-query symmetric key $SYM_{Key}$ to protect the DNS response, a fresh random nonce to enable query-response binding, and an ephemeral AES key for encrypting the DNS request.  
    The plaintext DNS query payload is constructed as: $Q = SYM_{Key} \,\|\, nonce \,\|\, DNS\_Query$. The client encrypts $Q$ using AES-GCM under the ephemeral AES key, producing the encrypted request $Q'$. To ensure that only the intended recursive resolver can recover the ephemeral AES key, the client encrypts it using the resolver's public key via RSA-OAEP. The resolver uses a dedicated RSA key pair for this purpose, separate from its TLS key.

    \item \textit{Client-proxy communication}: The client establishes a QUIC connection with the proxy and transmits the encrypted DNS request. The packet includes the resolver's address and port as routing metadata required for forwarding. Since the DNS payload is encrypted under the resolver's public key, the proxy and any on-path adversary cannot infer the queried domain.

    \item \textit{Proxy forwarding to the resolver}: Upon receiving the encrypted DNS packet, the proxy extracts the resolver's address from the metadata, checks it against a configured list of permitted resolvers, removes the routing metadata, and forwards the remaining encrypted message ($AES'_{Key}$ and $Q'$) unchanged over a persistent QUIC connection to the resolver, which it reuses for all subsequent queries. Consequently, the resolver observes only the proxy's IP address, preserving the client's anonymity.

    \sloppy \item \textit{Resolver-side processing}: The resolver decrypts the encrypted ephemeral AES key using its private key and then decrypts the DNS request payload to recover $(SYM_{Key},\,nonce,\,DNS\_Query)$. After resolving the DNS query, the resolver constructs the encrypted response by encrypting $(nonce \,\|\, DNS\_resp)$ using AES-GCM under the client-provided symmetric key $SYM_{Key}$.

    \item \textit{Proxy response reception}: The proxy receives the encrypted DNS response from the resolver. Because the response is encrypted with the client's symmetric key, the proxy cannot decrypt or inspect its contents.

    \item \textit{Response forwarding to the client}: The proxy forwards the encrypted DNS response to the client over the existing QUIC connection.

    \item \textit{Client-side response verification}: Upon receiving the response, the client decrypts it using $SYM_{Key}$, verifies the embedded $nonce$ to ensure query-response consistency, checks that the DNS response matches the query, and parses it to obtain the resolved address.
\end{enumerate}
Figure~\ref{fig:timing} also reports the median time of each step, measured over warm connections at 50~ms RTT (Section~\ref{sec:Experimental_Evaluation}). The four link traversals account for almost the entire latency, whereas the cryptographic operations at the client, proxy, and resolver each take less than a millisecond. Since the proxy reuses its connection to the resolver, no handshake appears on the proxy-resolver path.

\section{Experimental Evaluation}
\label{sec:Experimental_Evaluation}
This section evaluates the DNS resolution latency and message sizes of ODoQ compared with DoQ and ODoH. DoQ serves as the non-oblivious baseline, while ODoH is evaluated over both HTTP/3 (ODoH/H3) and HTTP/2 (ODoH/H2).

\subsection{Implementation}
\label{sec:Implementation}
\noindent\textbf{ODoQ:}
We implement ODoQ using the \texttt{aioquic} Python library\footnote{\texttt{aioquic} Library: \url{https://github.com/aiortc/aioquic}}. Our prototype instantiates the abstract encryption mechanism with AES-128-GCM~\cite{NIST_GCM} as the authenticated encryption primitive for both the query and the response, and with RSA-OAEP using SHA-256 and a 2048-bit key for the key transport. The nonce consists of 16 random bytes, and the AES-GCM associated data binds each ciphertext to its direction, so that a query cannot be replayed as a response. Encrypted payloads are transmitted directly over QUIC streams without HTTP encapsulation, and each message carries the 2-byte length prefix of DoQ~\cite{DoQ_RFC}. The client constructs the wire-format packet as:
{\setlength{\abovedisplayskip}{3pt}\setlength{\belowdisplayskip}{3pt}
\begin{multline*}
WirePacket = Ver_{1} \,\|\, HostLen_{1} \,\|\, HostBytes \,\| \\
UpstreamPort_{2} \,\|\, EncKeyLen_{2} \,\|\, AES'_{Key} \,\|\, Q'
\end{multline*}}
where $Q'$ consists of the 12-byte initialization vector, the AES-GCM ciphertext, and the 16-byte authentication tag, and $AES'_{Key}$ is the RSA-OAEP ciphertext of the ephemeral AES key. The proxy removes $HostLen_{1}$, $HostBytes$, and $UpstreamPort_{2}$, and forwards $Ver_{1} \,\|\, EncKeyLen_{2} \,\|\, AES'_{Key} \,\|\, Q'$ to the resolver, which returns $M = AES\text{-}GCM_{SYM_{Key}}(nonce \,\|\, DNS\_resp)$. For a resolver address of $n$ bytes and a 2048-bit RSA key, ODoQ therefore adds $n + 322$ bytes to a DNS query and 44 bytes to a DNS response.

The proxy keeps one persistent QUIC connection to each resolver and forwards every query on a new stream of this connection. To quantify the cost of connection management, we also evaluate a \textit{per-query} variant, which opens a new proxy-resolver connection for every query, and a variant that additionally waits for the QUIC closing period (three probe timeouts) before relaying the response. The latter occurs when a per-query connection is opened and closed with the asynchronous context manager of \texttt{aioquic}.

\noindent\textbf{ODoH:}
Public ODoH relays and targets run on different software and network paths, which makes a comparison with a local ODoQ deployment unfair. We therefore implement the ODoH client, relay, and target following RFC~9230~\cite{ODoH_RFC}, with HPKE\footnote{HPKE, RFC~9180: \url{https://www.rfc-editor.org/rfc/rfc9180}} using DHKEM(P-256, HKDF-SHA256), HKDF-SHA256, and AES-128-GCM, the same AEAD as in ODoQ. The target derives the response key from the HPKE exporter secret, so the response carries no additional key material. ODoH/H3 uses the HTTP/3 implementation of \texttt{aioquic}, and ODoH/H2 uses HTTP/2\footnote{\texttt{h2} Library: \url{https://github.com/python-hyper/h2}} over TLS~1.3 and TCP. In both cases, the relay keeps one persistent connection to the target, as the ODoQ proxy does.

\noindent\textbf{DoQ:}
DoQ uses the same client and resolver code as ODoQ with the oblivious layer disabled, so that the difference between the two isolates the cost of the oblivious design.

\subsection{Experimental Setup}
\label{sec:Setup}
We deploy all protocols on a single host (Intel Xeon Silver 4314 with 16 cores, Ubuntu 24.04) as Docker containers: a client, an ODoQ proxy, a resolver, an ODoH relay, an ODoH target, and an authoritative nameserver. Each container is pinned to a dedicated physical core, and each pair of communicating containers is connected by a separate virtual link. The resolver runs the DoQ and ODoQ frontends, and the ODoH target runs the ODoH frontend, each on top of a local Unbound recursive resolver\footnote{Unbound and NSD: \url{https://nlnetlabs.nl/}}. Unbound resolves the ten evaluated domains from an NSD authoritative nameserver serving local zones. Consequently, no query leaves the testbed, and all protocols share the same resolver software, caching policy, and network conditions.

We emulate network conditions with \texttt{tc netem}, applying half of the configured RTT at each end of a link. We use four profiles: no added delay (\textit{lan}), an RTT of 50~ms and of 100~ms on every client-facing and proxy-facing link, and an RTT of 50~ms with 5\% packet loss in each direction. The link between the resolver and the authoritative nameserver has an RTT of 10~ms in all profiles except \textit{lan}. The direct client-resolver link used by DoQ has the same RTT as the client-proxy link, so the proxy is placed as far from the client as the resolver.

\noindent\textbf{Methodology:}
Each run issues 15 queries for each of the ten domains (150 queries per run), and each configuration is repeated in three runs, giving 450 queries per configuration. We measure every protocol over warm, cold, and resumed connections, as defined in Section~\ref{sec:Introduction}; for a warm run, the client opens one connection before the first query and reuses it for all queries of the run. For cache hits, the client first queries every domain once without timing; for cache misses, every query carries a random label so that it misses the resolver cache. We also repeat every configuration with RFC~8467~\cite{RFC_8467} padding, with queries padded to 128 bytes and responses to 468 bytes. The order of configurations is randomized within each network profile, the resolver cache is flushed before every run, and the proxy and relay are restarted whenever the profile changes. All components log timestamps from the same monotonic clock, which also allows us to attribute the latency to individual hops. In total, our two measurement campaigns comprise 144,000 timed queries, none of which failed. Unless stated otherwise, we report medians for cache hits without padding.
\begin{figure}[t]
    \centering
    \includegraphics[width=0.88\columnwidth]{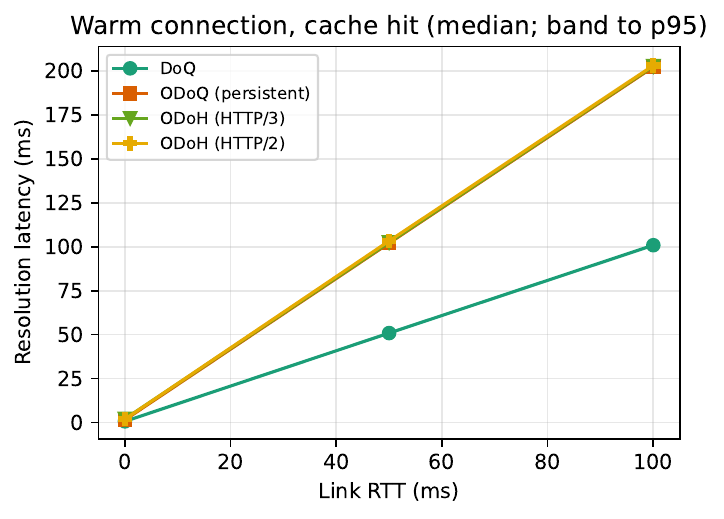}
    \caption{Median resolution latency over warm connections with cache hits; the band extends to the 95th percentile. Each point aggregates 450 queries.}
    \label{fig:latency-vs-rtt}
\end{figure}
\begin{table}[!b]
    \centering
    \caption{Median resolution latency (ms) for warm (W), cold (C), and resumed 0-RTT (R) connections with cache hits. ODoH/H2 has no resumed value, since TLS~1.3 resumption without early data saves no round trips.}
    \label{tab:conn-setup}
    \scriptsize
    \begin{tabular}{@{}lrrrrrr@{}}
    \toprule
     & \multicolumn{3}{c}{\textbf{RTT 50~ms}} & \multicolumn{3}{c}{\textbf{RTT 100~ms}} \\
    \cmidrule(lr){2-4}\cmidrule(lr){5-7}
    \textbf{Protocol} & \textbf{W} & \textbf{C} & \textbf{R} & \textbf{W} & \textbf{C} & \textbf{R} \\
    \midrule
    DoQ     & 50.9  & 106.4 & 54.9  & 100.9 & 206.5 & 105.0 \\
    ODoQ    & 102.1 & 157.9 & 105.8 & 202.3 & 308.2 & 205.9 \\
    ODoH/H3 & 102.4 & 158.6 & 106.5 & 202.7 & 308.8 & 206.6 \\
    ODoH/H2 & 103.3 & 204.9 & --    & 203.1 & 405.2 & --    \\
    \bottomrule
    \end{tabular}
\end{table}

\subsection{Results}
\label{sec:Results}
\noindent\textbf{Latency of Oblivious Resolution:}
Figure~\ref{fig:latency-vs-rtt} shows the median resolution latency over warm connections. DoQ requires one RTT, while all oblivious protocols require two, since the query traverses both the client-proxy and the proxy-resolver links. At 50~ms RTT, the median latency of DoQ is 50.87~ms, whereas ODoQ, ODoH/H3, and ODoH/H2 achieve 102.05~ms, 102.41~ms, and 103.30~ms, respectively. The same pattern holds at 100~ms RTT, so that the latency of each protocol grows linearly with the RTT, with a slope of one for DoQ and two for the oblivious protocols. The shaded bands, which extend to the 95th percentile, are barely visible, as the latency on a warm connection varies by less than 1~ms around the median. Without added delay, the difference isolates the computational cost: ODoQ adds 0.84~ms over DoQ, and ODoH adds 1.28--1.38~ms. A cache miss adds the 10~ms RTT to the authoritative nameserver for all protocols.

\noindent\textbf{Connection Setup:}
Table~\ref{tab:conn-setup} compares the three connection states. A cold connection adds one RTT for the QUIC handshake to every QUIC-based protocol. ODoH/H2 adds two RTTs, since TCP completes its own handshake before TLS can start: at 100~ms RTT, a cold ODoH/H2 query takes 405.21~ms, compared with 308.17~ms for ODoQ and 308.77~ms for ODoH/H3. With session resumption, QUIC carries the query as 0-RTT data and removes the handshake cost, so that ODoQ and ODoH/H3 resolve in 205.90~ms and 206.57~ms. Our ODoH/H2 implementation does not support TLS early data, and TLS~1.3 resumption without early data still requires the TCP and TLS round trips. Therefore, a new ODoH/H2 connection costs two RTTs more than a resumed QUIC connection.

\begin{figure}[!b]
    \centering
    \includegraphics[width=\columnwidth]{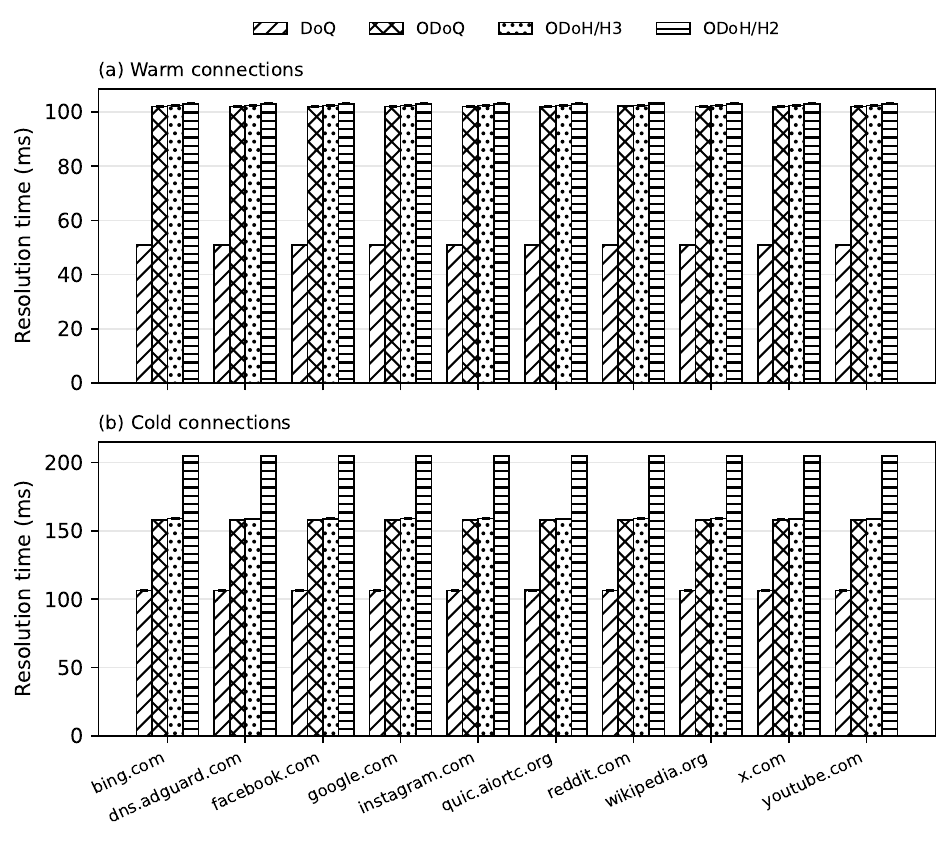}
    \caption{Per-domain resolution time over (a) warm and (b) cold connections at 50~ms RTT with cache hits. Bars show the mean over 45 queries per domain and protocol; error bars denote 95\% confidence intervals.}
    \label{fig:resolution-bars}
\end{figure}

\noindent\textbf{Per-Domain Resolution Time:}
Figure~\ref{fig:resolution-bars} shows the mean resolution time of each protocol for each of the ten domains at 50~ms RTT, with error bars denoting the 95\% confidence interval over 45 queries per domain and protocol. The bars are nearly identical across domains, since all domains are resolved from the same local zones and the latency is dominated by the network path rather than by the queried domain. On warm connections (Figure~\ref{fig:resolution-bars}a), the three oblivious protocols reach the same height of about two RTTs, while DoQ requires one RTT. On cold connections (Figure~\ref{fig:resolution-bars}b), the ODoH/H2 bars are one RTT taller than those of ODoQ and ODoH/H3 for every domain, which reflects the additional TCP handshake. The narrow confidence intervals indicate that these differences are stable across repeated runs.

\begin{figure}[t]
    \centering
    \includegraphics[width=0.88\columnwidth]{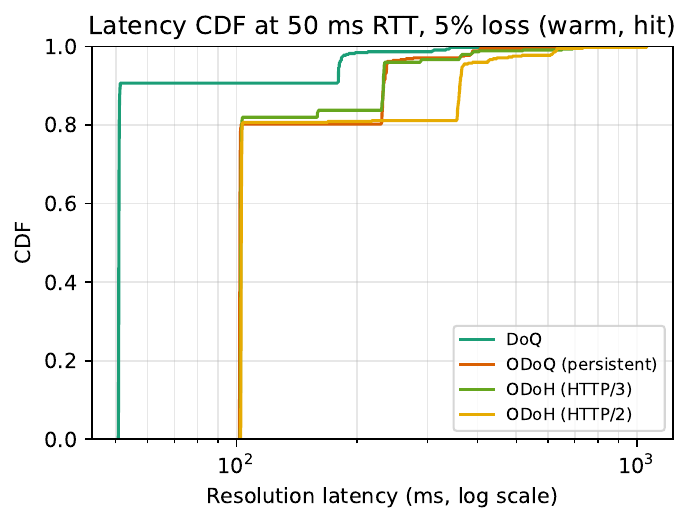}
    \caption{CDF of the resolution latency over warm connections at 50~ms RTT and 5\% packet loss in each direction (log scale).}
    \label{fig:cdf-loss}
\end{figure}

\noindent\textbf{Packet Loss:}
Under 5\% packet loss, the median latency remains unchanged, but the tail grows for all protocols (Figure~\ref{fig:cdf-loss}). Each curve in Figure~\ref{fig:cdf-loss} rises steeply at the loss-free latency of the protocol, and the queries that experience a loss form the flatter upper part of the curve, which extends to several hundred milliseconds. The oblivious protocols reach this point at a lower fraction of queries than DoQ, since their queries traverse twice as many lossy links. ODoH/H2 has the longest tail: on warm connections, its 95th-percentile latency is 367~ms, compared with 237~ms for ODoQ and 234~ms for ODoH/H3, and on cold connections it reaches 1263~ms, which is 2.3$\times$ that of ODoQ (542~ms). This difference is based on loss recovery rather than on head-of-line blocking, since the client sends one query at a time. A lost TCP SYN or SYN-ACK is retransmitted only after the initial retransmission timeout of 1~s, and the minimum TCP retransmission timeout of 200~ms on Linux exceeds the QUIC probe timeout, which is derived from the measured RTT.

\noindent\textbf{Proxy Connection Management:}
Reusing the proxy-resolver connection is essential for ODoQ. When the proxy opens a new connection for every query, each query pays an additional RTT for the handshake, raising the warm latency at $\sim$50~ms RTT from 101.99~ms to 156.69~ms. When the proxy additionally waits for the closing period of each connection before relaying the response, the latency grows to 93~ms without added delay and to 621~ms at 50~ms RTT (measured over 30 queries per configuration), since the closing period of three probe timeouts grows with the RTT.

\begin{figure}[t]
    \centering
    \includegraphics[width=\columnwidth]{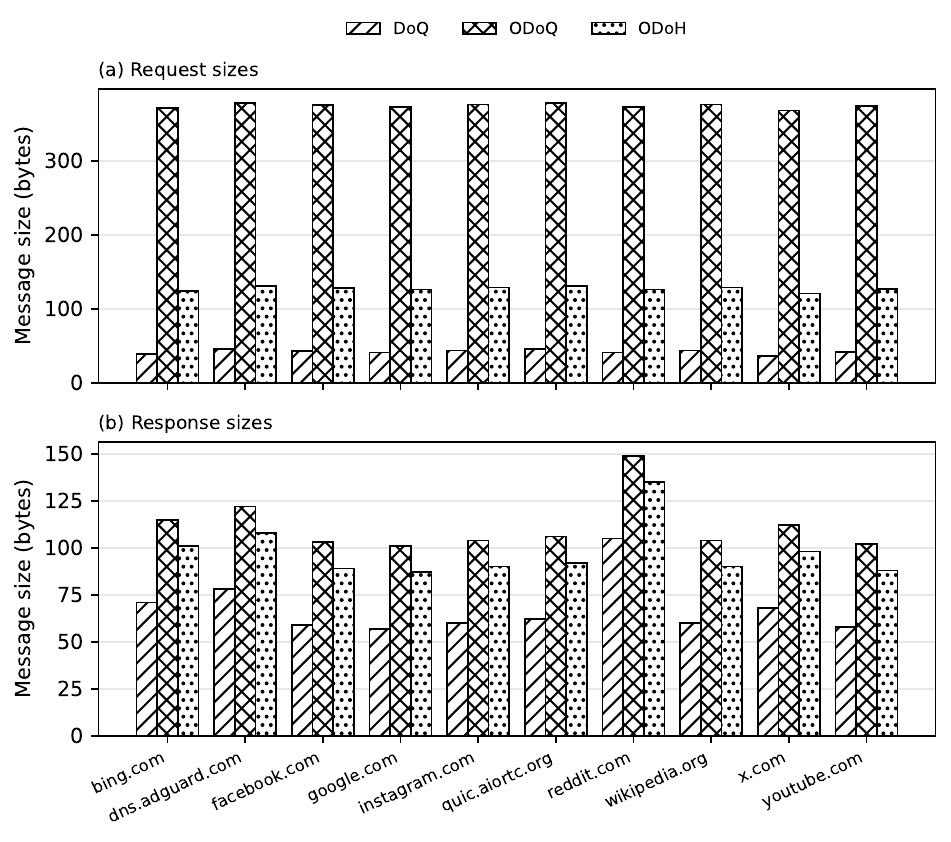}
    \caption{Per-domain (a) request and (b) response sizes on the QUIC stream (DoQ, ODoQ) or in the HTTP body (ODoH), without padding. Bars show the median over all queries per domain.}
    \label{fig:size-bars}
\end{figure}
\begin{table}[!b]
    \centering
    \caption{Median message size (bytes) on the QUIC stream (DoQ, ODoQ) or in the HTTP body (ODoH), with and without RFC~8467 padding.}
    \label{tab:sizes}
    \scriptsize
    \begin{tabular}{lrrrr}
    \toprule
     & \multicolumn{2}{c}{\textbf{No padding}} & \multicolumn{2}{c}{\textbf{RFC 8467}} \\
    \cmidrule(lr){2-3}\cmidrule(lr){4-5}
    \textbf{Protocol} & \textbf{Query} & \textbf{Response} & \textbf{Query} & \textbf{Response} \\
    \midrule
    DoQ  & 42  & 61  & 130 & 470 \\
    ODoQ & 374 & 105 & 462 & 514 \\
    ODoH & 128 & 91  & 215 & 500 \\
    \bottomrule
    \end{tabular}
\end{table}

\noindent\textbf{Message Sizes:}
Compared with DoQ, ODoQ adds 332 bytes to each query for a 10-byte resolver address, of which 256 bytes are the RSA-OAEP ciphertext of the ephemeral key, and 44 bytes to each response. ODoH adds 85 bytes to each query, of which 65 bytes are the HPKE encapsulated key on P-256 and 16 bytes the AES-GCM authentication tag, and 30 bytes to each response. On the wire, including QUIC framing and the HTTP/3 headers of ODoH, a query takes 74 bytes with DoQ, 406 bytes with ODoQ, and 216 bytes with ODoH/H3, so ODoQ queries are about twice as large as ODoH queries; replacing RSA-OAEP with HPKE in ODoQ would remove most of this difference. Figure~\ref{fig:size-bars} shows the request and response sizes for each domain. The request size grows with the length of the domain name, and the response size grows with the number of returned records; for example, \texttt{reddit.com}, which returns four \texttt{A} records, has the largest responses. Since the overhead of each protocol is constant, the bars keep the same order for every domain, with ODoQ the largest for both requests and responses; ODoH/H3 and ODoH/H2 carry the same message bodies and are shown as a single ODoH bar. Table~\ref{tab:sizes} summarizes the median sizes over all domains, with and without padding. With RFC~8467 padding, the DNS query is padded to 128 bytes and the response to 468 bytes before encryption, so the remaining differences between protocols are their constant overheads. Padding changed the median latency by less than 0.5~ms.

\takeaways{
    \item Without packet loss, the median resolution time of ODoQ stays within 1~ms of ODoH over HTTP/3, so the advantage of ODoQ over ODoH over HTTP/2 comes from QUIC, which saves one RTT for every new connection once the RTT exceeds a few milliseconds.
    \item An ODoQ query takes 406 bytes on the wire, about twice the 216 bytes of an ODoH/H3 query, mainly because the RSA-OAEP ciphertext of the key takes 256 bytes, against 65 bytes for the HPKE key.
}

\limitations{
All components run on a single machine with emulated delay and loss, and the authoritative nameserver answers from zone files written for the ten domains instead of from their real nameservers, so our results do not include the jitter of real Internet paths. All protocols are written in Python: without added delay, a cold ODoQ query takes 6.68~ms against 3.87~ms for ODoH/H2, because the QUIC handshake runs in Python, while TCP runs in the kernel and TLS in OpenSSL; this difference matters only when the RTT is below a few milliseconds. The client sends one query at a time, so we do not test head-of-line blocking between parallel queries.
}

\section{Conclusion and Future Scope}
\label{sec:conclusion}
We evaluated ODoQ against DoQ and against ODoH over HTTP/3 and HTTP/2 on the same controlled testbed. The oblivious layer adds less than 1.5~ms of computation over DoQ, and the median resolution time of ODoQ stays within 1~ms of ODoH over HTTP/3. Therefore, the advantage of ODoQ over ODoH over HTTP/2 comes from the QUIC transport rather than from the removal of the HTTP layer. ODoH over HTTP/2 requires an additional RTT for every new connection and suffers longer tail latency under packet loss. We further show that the ODoQ proxy must keep a persistent connection to the resolver, and that the RSA-OAEP key transport makes ODoQ queries about twice as large on the wire as ODoH queries. As future work, we plan to evaluate concurrent queries and wide-area deployments, and study the trust considerations of the intermediary proxy, including the replay of 0-RTT data, and resilience against active attacks.

\section*{Acknowledgement}
This work was supported by the Anusandhan National Research Foundation, Department of Science and Technology, Government of India, under Grant CRG/2023/008669.

\balance
\bibliographystyle{IEEEtran}
\bibliography{references}

\end{document}